\documentclass[final,5p,times,twocolumn,number,nopreprintline]{elsarticle}
\usepackage[T1]{fontenc}
\usepackage[utf8]{inputenc}
\usepackage{xcolor}
\usepackage{amsmath}
\usepackage{graphicx}
\usepackage{microtype}
\usepackage[bookmarks=false,
 breaklinks=false,pdfborder={0 0 1},backref=false,colorlinks=true]
 {hyperref}
\hypersetup{
 linkcolor=blue,citecolor=blue,urlcolor=blue}

\makeatletter
\journal{Physics Letters B}
\usepackage{flushend}
\biboptions{sort&compress}

\newcommand{\dedication}[1]{\g@addto@macro\elsaddress{\par\normalsize\itshape #1\par}}

\makeatother

\begin{document}
\begin{frontmatter}
\title{The mass gap from the nonlinear thermodynamic Bethe ansatz}
\author{Zoltán Bajnok}
\address{HUN-REN Wigner Research Centre for Physics,\\
Konkoly-Thege Miklós u. 29-33, 1121 Budapest, Hungary}
\dedication{In memory of Alyosha Zamolodchikov}
\begin{abstract}
We propose an alternative way of deriving exact mass--coupling relations
in integrably perturbed conformal field theories. The usual approach
is to couple an external field to a conserved charge and study the
resulting linear Bethe ansatz equation in the large-field limit. Here
we expand the nonlinear thermodynamic Bethe ansatz (TBA) equation
analytically at small volume. Comparing the energy levels with conformal
perturbation theory allows us to determine both the mass gap and a
diagonal three-point coupling of the perturbing field. We illustrate
the method using the simplest example, the Lee--Yang TBA equation,
which also describes the ground state of the scaling three-state Potts
model in the disordered phase. The key step is to evaluate an integral
derived in earlier work with Romuald Janik. It measures the overlap
of a kink with the tail of an antikink. For each state we need only
the amplitude of the kink tail, which we obtain from the correspondence
between ordinary differential equations and integrable models.
\end{abstract}
\end{frontmatter}

\section{Introduction}

One of the questions I find most interesting in quantum field theory
is how to relate what we see at short distances to what we see at
large distances. At short distances, in the ultraviolet, we usually
start with a Lagrangian. We specify the fields and the couplings that
determine how they interact. At large distances, in the infrared,
we see particles. We can measure their masses and observe how they
scatter. Given the couplings in the Lagrangian, can we calculate the
mass gap, that is, the mass of the lightest particle?

It sounds simple enough. Yet proving that four-dimensional quantum
Yang--Mills theory exists and has a positive mass gap is a million-dollar
problem~\cite{JW}.

In two-dimensional integrable theories we can sometimes answer the
question exactly. Let me recall how Hasenfratz, Maggiore and Niedermayer~\cite{HMN}
did it in 1990 for the O(3) and O(4) nonlinear sigma models. They
coupled an external field to a conserved charge and calculated the
change in the ground-state energy density in two ways. At large field
they could use ordinary perturbation theory, since both models are
asymptotically free. Starting from the exact scattering matrix proposed
by the Zamolodchikov brothers~\cite{ZZ}, they could calculate the
same quantity by solving the linear integral equation of the zero-temperature
Bethe ansatz. Comparing the two large-field expansions gave them the
mass of the particle in units of the scale generated by the running
coupling. Hasenfratz and Niedermayer extended the result to the general
O(N) sigma model~\cite{HN}.

Around the same time, Alyosha Zamolodchikov~\cite{Ztba} had a beautiful
idea that works even when there is no suitable conserved charge.\footnote{Ferenc Niedermayer told me that during Alyosha’s visit to Bern the
two groups influenced each other’s work.} He put the theory on a circle and varied its circumference. Making
the circle small allows us to probe short distances. For a theory
obtained by perturbing a conformal field theory (CFT) we can then
calculate the energy levels by conformal perturbation theory. But
we can also start from the masses and scattering amplitudes of the
particles. Using the thermodynamic Bethe ansatz (TBA) of Yang and
Yang~\cite{YY}, Alyosha wrote down a nonlinear integral equation
for the ground-state energy on a circle of any size. All one had to
do was to expand its solution at small volume and compare the two
answers.

In the Lee--Yang and three-state Potts models Alyosha managed to
calculate the first two terms analytically. They gave him the effective
central charge and the bulk energy density. To find the mass gap he
needed one more term, the first nonvanishing correction in conformal
perturbation theory. This was where he had to resort to numerics~\cite{Ztba}.

For his exact calculation in the sine--Gordon model Alyosha himself
turned to the external-field method of Hasenfratz, Maggiore and Niedermayer.
By coupling the field to the topological charge he obtained the relation
between the soliton mass and the coupling. Quantum group reduction
then gave him the mass--coupling relations for a whole family of
perturbed minimal models~\cite{Zmass}.

The external-field method soon became a standard way of calculating
mass gaps. It was used for the Gross--Neveu model and its chiral
counterpart~\cite{FNW,FNN}. Balog, Naik, Niedermayer and Weisz calculated
the mass gap of the SU(N) principal chiral model~\cite{BNNW}. Hollowood
extended this calculation to all classical Lie algebras~\cite{Hollowood}.
Evans and Hollowood also studied the supersymmetric O(N) and complex
projective sigma models~\cite{EH,EHCP} and the supersymmetric SU(N)
principal chiral model~\cite{EHPCM}. Other examples include a deformation
of the O(4) model~\cite{BF} and sigma models on symmetric spaces~\cite{Bab}.
When there are several independent mass scales, one needs further
ideas. In the two-scale homogeneous sine--Gordon model, for instance,
we used form factor perturbation theory and Ward identities~\cite{HSGshort,HSG}.

When Chaiho Rim and I visited Alyosha in Montpellier to finish our
paper on the boundary sinh--Gordon model~\cite{BRZ}, we also talked
about the small-volume expansion of the Lee--Yang TBA. I told him
how much I wanted to calculate that first perturbative coefficient
analytically. He got very excited. When I explained that I was going
to do it by looking very carefully at the numerical solution, he was
just as disappointed.

Years later, Romuald Janik and I managed to write the coefficient
as an integral~\cite{BJ}. Let me give an idea of what we found.
At small volume the solution of the TBA equation has a long, almost
flat region. The two ends of this plateau have the same shape, one
being the mirror image of the other. We call them the kink and the
antikink. However far apart we move them, the tail of the antikink
still reaches the kink. It is this small overlap that gives the first
perturbative correction.\footnote{For related work on three-point couplings in sine--Gordon theory
and in minimal models see Refs.~\cite{H,HR,HRM}.}

We now had three integrals involving the kink, one for each term in
the expansion. Alyosha had found a clever trick for each of the first
two. Both tricks allowed him to do the integral without solving the
kink equation explicitly. What was the trick for the third one?

In October 2026 I asked ChatGPT 6.0 to do the integral. It did, using
a Mellin transform. One factor of the tail amplitude came from the
incoming antikink. The integral supplied a second factor, this time
from the kink itself. The energy correction was therefore proportional
to the square of the amplitude.\footnote{Rutkevich~\cite{Rut} found a similar dependence on the kink amplitude
in the sine--Gordon model. He used the known mass--coupling relation
to determine the amplitude. Here we use the amplitude to determine
the mass--coupling relation.} I have since found a second derivation, by deforming the integration
contour.

This leaves us with the amplitude of the tail. For the Lee--Yang
model it was already known from the nonlocal integrals of motion evaluated
by Bazhanov, Lukyanov and Zamolodchikov~\cite{BLZ}. I would like
to keep the two sides of the calculation separate and use the CFT
correlation functions only when we compare the two expansions. We
shall therefore start from the functional relation satisfied by the
kink. The correspondence between ordinary differential equations and
integrable models (ODE/IM)~\cite{DTode,DTQ,BLZQ} allows us to read
off the amplitude from the solution of an ordinary differential equation
in the conformal limit. Tateo~\cite{Tateo} recently used the massive
ODE/IM correspondence to calculate the first few coefficients of the
Lee--Yang ground-state energy. Here we use ODE/IM only to fix the
kink tails in the conformal limit.

Let me explain how the trick works, starting with the ground state.
In both models we can read off the mass gap from the energy of the
conformal vacuum. In the three-state Potts model this is the ground
state, while in the Lee--Yang model it is the first excited state.
Once we know the Lee--Yang mass gap we can return to the ground state
and calculate the three-point coupling that Alyosha had used as input.

To my knowledge, this is the first analytic small-volume expansion
of the nonlinear TBA to yield both the mass--coupling relation and
a diagonal three-point coupling of the perturbing field in closed
form. I have chosen the Lee--Yang model because it has the simplest
TBA. I expect the method to work for other theories with diagonal
scattering. It may even extend to TBA equations with auxiliary degrees
of freedom, the magnons.

\section{Two descriptions of the finite-volume spectrum}

Let us put the theory on a circle of circumference $R$ and follow
one of its energy levels as we vary $R$. We can calculate this level
in two ways, starting either from the perturbed CFT or from the particle
masses and scattering amplitudes. For the moment let us leave open
whether this is the ground state or an excited state.

\emph{Conformal perturbation theory.} At short distances we start
with a CFT of central charge $c$ and perturb it by a spinless primary
field $\Phi$ of conformal weights $(h,h)$. We assume that the perturbation
preserves integrability and is relevant, i.e. $h<1$. On the plane
we normalize the field by $\langle\Phi(z,\bar{z})\Phi(0)\rangle=|z|^{-4h}$.
On the cylinder, with $x$ the coordinate along the circle and $y$
Euclidean time, the action is
\begin{equation}
\mathcal{A}=\mathcal{A}_{\mathrm{CFT}}+\rho\lambda\int^{\infty}_{-\infty}dy\int^{R}_{0}dx\,\Phi(x,y).\label{action}
\end{equation}
I have included the phase $\rho$ so that we can keep $\lambda$ real
and positive in both examples.

In the scaling three-state Potts model ($c=4/5$) we perturb by the
thermal operator ($h=2/5$). In the disordered phase we take $\rho=1$~\cite{LT,Fateev}.
In the Lee--Yang model ($c=-22/5$) we perturb by the only nontrivial
primary field ($h=-1/5$)~\cite{CardyLY}. With our normalization
its three-point coupling is imaginary. We choose $C_{\Phi\Phi\Phi}=iC$
with $C>0$ and take $\rho=i$~\cite{PT}.

Let $|\Psi\rangle$ be the state of the CFT to which our level tends
as $R$ goes to zero, and let $h_{\Psi}$ and $\bar{h}_{\Psi}$ be
its left and right conformal weights. Since $\Phi$ has scaling dimension
$2h$, the coupling has mass dimension $2-2h$. A convenient dimensionless
expansion parameter is $g=\lambda(R/2\pi)^{2-2h}$. For the nondegenerate
levels we shall consider, conformal perturbation theory (CPT) gives~\cite{Ztba,KM}
\begin{equation}
\frac{R}{2\pi}E^{\mathrm{CPT}}_{\Psi}(R)=h_{\Psi}+\bar{h}_{\Psi}-\frac{c}{12}+\sum^{\infty}_{n=1}a^{\Psi}_{n}g^{n}.\label{cpt}
\end{equation}

To first order, the energy shift is the expectation value of the perturbation
in the unperturbed state. To evaluate it we use the map $z=\exp[2\pi(y+ix)/R]$
from the cylinder to the plane. The point $x=y=0$ maps to $z=1$.
The field there picks up a factor $(2\pi/R)^{2h}$, and the spatial
integral simply gives $R$. Thus, for a normalized primary state,
\begin{equation}
a^{\Psi}_{1}=2\pi\rho\,\langle\Psi|\Phi(1)|\Psi\rangle\equiv2\pi\rho\,\langle\Phi(1)\rangle_{\Psi}=2\pi\rho\,C_{\Psi\Phi\Psi}.\label{first}
\end{equation}
Here and below we suppress the second argument $\bar{z}$. The two
copies of $\Psi$ in the three-point function stand for the state
at the origin of the plane and its dual at infinity. This is what
we mean by a diagonal three-point coupling.

At higher orders only connected correlation functions enter, since
we extract the energy from the logarithm of the Euclidean evolution
amplitude. By translation invariance we can fix one insertion at the
origin of the cylinder, so that $z_{1}=1$ on the plane. The same
map gives the formal expression
\begin{equation}
a^{\Psi}_{n}=\frac{2\pi(-1)^{n-1}\rho^{n}}{n!}\int\!\prod^{n}_{j=2}\!\frac{d^{2}z_{j}}{|z_{j}|^{2-2h}}\langle\Phi(z_{1})\cdots\Phi(z_{n})\rangle_{\Psi,\mathrm{conn}}.\label{connected}
\end{equation}
Here $d^{2}z=d(\mathrm{Re}\,z)\,d(\mathrm{Im}\,z)$ and each integral
extends over the whole plane. The power of $|z_{j}|$ comes from transforming
both the field and the integration measure. In general, coincident
insertions may require ultraviolet subtractions. In our examples the
subtlety comes instead from intermediate states of lower energy.

There is one particularly useful choice of state. Take $|\Psi\rangle=|I\rangle$,
the conformal vacuum. This is the state corresponding to the identity
operator. The one-point function of $\Phi$ on the plane vanishes,
so $a^{I}_{1}=0$. At second order we need just the two-point function
we normalized at the outset. Writing $a^{I}_{2}=-\rho^{2}c_{2}(h)$,
we find~\cite{BJ,KM}
\begin{equation}
c_{2}(h)=\pi\int_{\mathbb{C}}\frac{d^{2}z}{|z|^{2-2h}|1-z|^{4h}}=\pi^{2}\frac{\Gamma(h)^{2}\Gamma(1-2h)}{\Gamma(1-h)^{2}\Gamma(2h)}.\label{ctwo}
\end{equation}
The integral converges for $0<h<1/2$, which includes the Potts model.
There the conformal vacuum is the ground state.

In the nonunitary Lee--Yang model the state $|\Phi\rangle$ has negative
conformal weight and lies below $|I\rangle$. Thus $|\Phi\rangle$
is the ground state and $|I\rangle$ the first excited state. We can
see the effect of this lower state in the integral. The regions $z\to0$
and $z\to\infty$ correspond to arbitrarily long propagation of $|\Phi\rangle$
in Euclidean time. The integral diverges at both ends. In ordinary
perturbation theory the same intermediate state simply gives an energy
denominator of the opposite sign. We obtain the second-order energy
shift by analytically continuing the ratio of gamma functions in Eq.~\eqref{ctwo}
to $h=-1/5$~\cite{BJ}.

\emph{The mass gap.} Suppose that the perturbation generates a mass
gap $m$. If there is only one dimensionful coupling, dimensional
analysis tells us that
\begin{equation}
\lambda=\kappa m^{2-2h}.\label{masscoupling}
\end{equation}
To determine the constant $\kappa$, let us calculate the same energy
level from the scattering data. In this infrared description we know
the particle masses and can expand in the dimensionless volume $r=mR$.

Before comparing the two calculations we have to agree on the zero
of energy. In the TBA we subtract the bulk energy $\epsilon_{\mathrm{bulk}}R$,
where $\epsilon_{\mathrm{bulk}}$ is the ground-state energy density
in infinite volume. This subtraction is the same for every level.
Thus $E^{\mathrm{TBA}}_{\Psi}(R)=E^{\mathrm{CPT}}_{\Psi}(R)-\epsilon_{\mathrm{bulk}}R$.

Let us introduce the scaling function $c_{\Psi}(r)=-6RE^{\mathrm{TBA}}_{\Psi}(R)/\pi$.
The reason for this normalization becomes clear in the conformal limit.
By Eq.~\eqref{cpt} we have $c_{\Psi}(0)=c-12(h_{\Psi}+\bar{h}_{\Psi})$.
For the ground state we drop the subscript. The scaling function $c(r)$
therefore tends to the effective central charge $c_{\mathrm{eff}}=c-24h_{\min}$,
where $h_{\min}$ is the lowest conformal weight. This gives $4/5$
for the Potts model and $2/5$ for the Lee--Yang model.

At small volume the scaling function has the expansion
\begin{equation}
c_{\Psi}(r)=c_{\Psi}(0)+\frac{6\epsilon_{\mathrm{bulk}}}{\pi m^{2}}r^{2}+\sum^{\infty}_{n=1}b^{\Psi}_{n}r^{n(2-2h)}.\label{expansion}
\end{equation}
Since $g=\kappa(r/2\pi)^{2-2h}$, comparison with Eq.~\eqref{cpt}
gives
\begin{equation}
b^{\Psi}_{n}=-12\left(\frac{\kappa}{(2\pi)^{2-2h}}\right)^{n}a^{\Psi}_{n}.\label{map}
\end{equation}

Now we see why the identity state is so useful. We know $a^{I}_{2}$
from Eq.~\eqref{ctwo}, so calculating $b^{I}_{2}$ from the TBA
fixes $\kappa$. Once we know $\kappa$, the first-order coefficient
$b^{\Psi}_{1}$ gives us the diagonal three-point coupling $C_{\Psi\Phi\Psi}$
by Eq.~\eqref{first}. For the first step we need the excited-state
TBA in the Lee--Yang model~\cite{BLZ,DT,BEDP}. In the Potts model
the ground-state TBA suffices.

\emph{One equation for two models.} Let us start with the Lee--Yang
ground state. There is only one species of particle. We parametrize
its energy and momentum by the rapidity $\theta$, so that $E=m\cosh\theta$
and $p=m\sinh\theta$. Using $\theta$ also for the rapidity difference,
we have the two-particle scattering amplitude~\cite{Ztba,CM}
\[
S(\theta)=\frac{\sinh\theta+i\sqrt{3}/2}{\sinh\theta-i\sqrt{3}/2}.
\]
The derivative of the scattering phase gives the TBA kernel
\begin{equation}
\varphi(\theta)=-i\frac{d}{d\theta}\log S(\theta)=-\frac{\sqrt{3}\cosh\theta}{\sinh^{2}\theta+3/4}.\label{kernel}
\end{equation}
We use the convolution $(\varphi\star f)(\theta)=\int^{\infty}_{-\infty}\frac{d\theta'}{2\pi}\,\varphi(\theta-\theta')f(\theta')$.

The unknown in the TBA equation is the pseudoenergy $\epsilon(\theta)$.
Writing $Y=e^{\epsilon}$ and $L=\log(1+Y^{-1})$, we have~\cite{Ztba}
\begin{equation}
\epsilon(\theta)=r\cosh\theta-(\varphi\star L)(\theta).\label{tba}
\end{equation}
The first term, the one-particle energy times the circumference, is
called the driving term. The second term accounts for scattering.
It is the dependence of $L$ on $\epsilon$ that makes the equation
nonlinear. Once we know $L$ we can calculate the ground-state scaling
function
\begin{equation}
c(r)=\frac{3r}{\pi^{2}}\int^{\infty}_{-\infty}d\theta\,\cosh\theta\,L(\theta).\label{massive}
\end{equation}

In the disordered phase of the three-state Potts model there are two
particles, $A$ and $\bar{A}$, of the same mass $m$. Charge conjugation
makes their ground-state pseudoenergies equal. The scattering amplitudes
of Köberle and Swieca~\cite{KS} obey $S_{AA}(\theta)S_{A\bar{A}}(\theta)=S(\theta)$,
so the two scattering kernels add up to $\varphi(\theta)$. We therefore
have to solve precisely Eq.~\eqref{tba}. Each particle contributes
a copy of Eq.~\eqref{massive}, so at the same value of $r$ we have~\cite{Ztba,BJ,LT}
\begin{equation}
c^{\mathrm{Potts}}(r)=2c^{\mathrm{LY}}(r).\label{twice}
\end{equation}

We have already seen this factor of two in the effective central charges.
It is instructive to look at the first perturbative correction as
well. In the Potts model it is of second order and $2(2-2h)=12/5$.
In the Lee--Yang model it is of first order and $2-2h=12/5$. By
Eq.~\eqref{twice} we therefore have $b^{I,\mathrm{Potts}}_{2}=2b^{\Phi,\mathrm{LY}}_{1}$.
A single calculation of the coefficient of $r^{12/5}$ in Eq.~\eqref{massive}
determines $\kappa$ in the Potts model and the product $\kappa C$
in the Lee--Yang model.

\emph{The $Y$-system.} Let us shift $\theta$ in Eq.~\eqref{tba}
by $\pm i\pi/3$ and add the two equations. The two driving terms
add up to the original one. Away from the origin the shifted kernels
do the same. There is a subtlety, however. As we shift the two kernels,
the poles of $\varphi$ at $\pm i\pi/3$ approach the integration
contour from opposite sides. Taking the limits from inside the strip
$|\mathrm{Im}\,\theta|<\pi/3$, each pole contributes $-L(\theta)/2$
to the sum of the convolutions. The sum is thus $(\varphi\star L)(\theta)-L(\theta)$.
With the minus sign in Eq.~\eqref{tba} this gives
\[
\epsilon(\theta+i\pi/3)+\epsilon(\theta-i\pi/3)=\epsilon(\theta)+L(\theta).
\]
Exponentiating, we obtain the $Y$-system~\cite{BJ,BLZ,ZY}
\begin{equation}
Y\left(\theta+i\pi/3\right)Y\left(\theta-i\pi/3\right)=1+Y(\theta).\label{ysys}
\end{equation}
This relation allows us to continue $Y$ meromorphically to the whole
rapidity plane. Let us iterate it in steps of $i\pi/3$. After five
steps we are back where we started, so $Y(\theta+5i\pi/3)=Y(\theta)$.

\section{The small-volume expansion of the TBA}

\emph{The plateau and its two edges.} Until we return to the Potts
model, $c(r)$ denotes the Lee--Yang ground-state scaling function.
Let us see how the power $r^{12/5}$ predicted by CPT arises in the
TBA.

\begin{figure}[htbp]
\begin{centering}
\includegraphics[width=1\columnwidth]{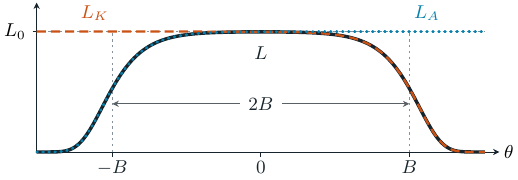}
\par\end{centering}
\caption{Numerical solution of the Lee--Yang TBA at $r=0.01$. The solid curve
$L$ follows the antikink $L_{A}$ (dotted) near $-B$ and the kink
$L_{K}$ (dashed) near $B$.}\label{fig:plateau}
\end{figure}

Figure~\ref{fig:plateau} shows $L(\theta)$ at small volume. To
see why it has this shape, write $r\cosh\theta=e^{\theta-B}+e^{-\theta-B}$,
with $B=\log(2/r)$. Well inside the interval $-B<\theta<B$ both
exponentials are small and $L$ is nearly constant. We use the subscript
$0$ for the limiting plateau values. Since $\int d\theta\,\varphi(\theta)/(2\pi)=-1$,
Eq.~\eqref{tba} gives $\epsilon_{0}=L_{0}$, or $Y^{2}_{0}=1+Y_{0}$.
The positive root is the golden ratio $Y_{0}=(1+\sqrt{5})/2$, so
$\epsilon_{0}=L_{0}=\log Y_{0}$.

To follow the right edge as $r\to0$, keep $s=\theta-B$ fixed. The
first exponential is then $e^{s}$ and the second tends to zero. If
we drop the second exponential in Eq.~\eqref{tba}, the driving term
is $(r/2)e^{\theta}$. We call the resulting solution the kink and
denote it by $\epsilon_{K}(\theta)$. As the figure shows, $L_{K}(\theta)$
follows the right edge of $L$. Its reflection $L_{A}(\theta)=L_{K}(-\theta)$
describes the antikink at the left edge.

In the shifted variable we write $f_{+}(s)=f_{K}(B+s)$ for $f=\epsilon,Y,L$.
The kink equation no longer depends on $r$,
\begin{equation}
\epsilon_{+}(s)=e^{s}-(\varphi\star L_{+})(s).\label{kink}
\end{equation}

To see how the kink approaches the plateau, let us look at the filling
fraction $n(s)=1/(1+Y_{+}(s))$. Its plateau value is $n_{0}=1/(1+Y_{0})$.
Since $dL_{+}/d\epsilon_{+}=-n$, we can separate off the linear term
in the expansion about the plateau,
\[
L_{+}(s)-L_{0}=-n_{0}[\epsilon_{+}(s)-\epsilon_{0}]+U(s).
\]
The remainder has a simple interpretation. Writing $L_{+}=-\log(1-n)$
and $\epsilon_{+}=\log[(1-n)/n]$, we find
\[
U(s)=n_{0}\log\frac{n_{0}}{n(s)}+(1-n_{0})\log\frac{1-n_{0}}{1-n(s)}.
\]
In the ground state $n(s)$ and $1-n(s)$ are the probabilities that
an available state at rapidity $s$ is occupied or empty. Thus $U(s)$
is the relative entropy of the plateau distribution with respect to
the local one. It is non-negative and starts at second order in $\epsilon_{+}-\epsilon_{0}$.

The kink satisfies the same $Y$-system~\eqref{ysys}. Taking the
logarithm and subtracting the plateau value gives
\begin{equation}
\sum_{\pm}[\epsilon_{+}(s\pm i\pi/3)-\epsilon_{0}]=(1-n_{0})[\epsilon_{+}(s)-\epsilon_{0}]+U(s).\label{defs}
\end{equation}
The imaginary period of $Y_{+}$ suggests that the kink approaches
the plateau as $\epsilon_{+}(s)-\epsilon_{0}\sim Ae^{\alpha s}$ for
$s\to-\infty$. The two shifts multiply this tail by $e^{\pm i\pi\alpha/3}$,
while $U(s)$ is of order $e^{2\alpha s}$. To leading order we therefore
have
\begin{equation}
2\cos(\pi\alpha/3)=1-n_{0}=1/Y_{0}.\label{exponent}
\end{equation}
Since $1/Y_{0}=2\cos(2\pi/5)$, the smallest positive solution is
$\alpha=6/5$. We shall calculate the amplitude $A$ in~\ref{app:tails},
with the driving term normalized as in Eq.~\eqref{kink}.

Let us now return to the scaling function. Since $L$ is even, Eq.~\eqref{massive}
gives $\pi^{2}c(r)/6=\int ds\,e^{s}L(B+s)$. Figure~\ref{fig:plateau}
suggests approximating $L$ by $L_{K}+L_{A}-L_{0}$, subtracting $L_{0}$
to avoid counting the plateau twice. In the shifted variable this
reads
\[
L(B+s)\simeq L_{+}(s)+L_{+}(-2B-s)-L_{0}.
\]
The kink gives the conformal term. In the antikink contribution, changing
$s$ to $-2B-s$ brings out a factor $e^{-2B}=(r/2)^{2}$ and gives
the bulk term.

The first perturbative correction comes from the response of the kink
to the tail of the antikink. At fixed $s$ this tail is $\epsilon_{+}(-2B-s)-\epsilon_{0}\sim Ae^{-\alpha(2B+s)}$.
The separation $2B$ thus accounts for the power $e^{-2\alpha B}=(r/2)^{12/5}$.
The same change in pseudoenergy affects $L$ differently on the kink
and on the plateau. The difference between the two slopes is $n_{0}-n(s)$,
precisely the derivative of $U$ with respect to $\epsilon_{+}$.
As we shall see, this gives
\begin{align}
\frac{\pi^{2}}{6}c(r) & =\int ds\,e^{s}L_{+}(s)+\left(\frac{r}{2}\right)^{2}\int ds\,e^{-s}[L_{+}(s)-L_{0}]\nonumber \\
 & \quad+A\left(\frac{r}{2}\right)^{2\alpha}H(\alpha)+o(r^{2\alpha}),\label{three}
\end{align}
where
\begin{equation}
H(p)=\int ds\,e^{-ps}U'(s)=\int ds\,e^{-ps}[n_{0}-n(s)]\epsilon_{+}'(s).\label{overlap}
\end{equation}

Let me recall how Romuald and I obtained the last term in Eq.~\eqref{three}~\cite{BJ}.
Denote by $\delta L(s)$ the difference between $L(B+s)$ and $L_{+}(s)+L_{+}(-2B-s)-L_{0}$.
Subtracting the kink and antikink equations from the massive TBA gives
\[
\epsilon(B+s)-\epsilon_{+}(s)=\epsilon_{+}(-2B-s)-\epsilon_{0}-(\varphi\star\delta L)(s).
\]
At fixed $s$ we expand the massive solution about the kink and the
antikink tail about the plateau,
\begin{align*}
L(B+s)-L_{+}(s) & \simeq-n(s)[\epsilon(B+s)-\epsilon_{+}(s)],\\
L_{+}(-2B-s)-L_{0} & \simeq-n_{0}[\epsilon_{+}(-2B-s)-\epsilon_{0}].
\end{align*}
Subtracting the second line from the first gives $\delta L(s)$. Using
the TBA relation above and the leading antikink tail, we find
\begin{equation}
\delta L-n(\varphi\star\delta L)\simeq A[n_{0}-n(s)]e^{-\alpha(2B+s)}.\label{response}
\end{equation}

For the scaling function we only need $\int ds\,e^{s}\delta L(s)$.
The trick is to differentiate Eq.~\eqref{kink} and write $e^{s}=\epsilon_{+}'-\varphi\star(n\epsilon_{+}')$.
Since $\varphi$ is even, we can move the convolution onto $\delta L$
and obtain
\begin{equation}
\int ds\,e^{s}\delta L=\int ds\,\epsilon_{+}'[\delta L-n(\varphi\star\delta L)].
\end{equation}
We can now insert Eq.~\eqref{response} under the integral.\footnote{Since $\alpha>1$, $e^{-\alpha s}|\epsilon_{+}(s)-\epsilon_{0}|$
is bounded at both ends. First omit $\varphi\star\delta L$ in the
pseudoenergy difference. Since $0<L''(\epsilon)\leq1/4$, the error
in adding the two profiles is at most a quarter of the product of
the absolute deviations of the two pseudoenergies from the plateau,
hence uniformly $O(e^{-2\alpha B})$. Restoring the convolution preserves
this bound on $\delta L$. Indeed, $\int|\varphi|\,ds/(2\pi)=1$ and
both pseudoenergies being compared are at least $-\epsilon_{0}$,
so $|dL/d\epsilon|\leq(1+e^{-\epsilon_{0}})^{-1}<1$ between them.
For $s>0$ the bounded first derivative gives the stronger bound $O(e^{-2\alpha B-\alpha s})$
from the incoming tail, and the filling fraction decays still faster.
After division by $e^{-2\alpha B}$ the integrand on the right is
bounded by a constant times $e^{\alpha s}$ for $s<0$ and $e^{(1-\alpha)s}$
for $s>0$.} The factor $[n_{0}-n(s)]\epsilon_{+}'(s)$ is just $U'(s)$, so we
obtain $A(r/2)^{2\alpha}H(\alpha)$ without solving for $\delta L$.

\emph{The conformal and bulk terms.} Let us evaluate the three terms
in Eq.~\eqref{three} in turn. Following Alyosha~\cite{Ztba}, we
first integrate by parts to get $\int ds\,e^{s}L_{+}=-\int ds\,e^{s}L_{+}'$.
For $e^{s}$ we use Eq.~\eqref{kink} on the right and its derivative
on the left. When we add the two expressions, the convolutions cancel
by the evenness of $\varphi$. Thus
\begin{equation}
\int ds\,e^{s}L_{+}=\frac{1}{2}\int ds\,(\epsilon_{+}'L_{+}-\epsilon_{+}L_{+}')=\mathcal{L}(n_{0}),\label{dilog}
\end{equation}
where $\mathcal{L}(x)=\operatorname{Li}_{2}(x)+\tfrac{1}{2}\log x\log(1-x)$
is the Rogers dilogarithm. Indeed, writing $L_{+}=-\log(1-n)$ and
$\epsilon_{+}=\log[(1-n)/n]$ turns the integrand, including the factor
$1/2$, into $-d\mathcal{L}(n(s))/ds$. As $n$ goes from $n_{0}=1/Y^{2}_{0}$
to zero, we get $\mathcal{L}(n_{0})=\pi^{2}/15$ and hence $c(0)=2/5$.

For the bulk term, let us subtract the plateau equation from Eq.~\eqref{kink},
\[
\epsilon_{+}(s)-\epsilon_{0}=e^{s}-[\varphi\star(L_{+}-L_{0})](s).
\]
As $s\to-\infty$ the left-hand side decays as $e^{6s/5}$, faster
than $e^{s}$. The convolution must therefore cancel the driving term.
Dividing by $e^{s}$ and using $e^{-s}\varphi(s-t)\to-2\sqrt{3}\,e^{-t}$,
we find
\begin{equation}
\int dt\,e^{-t}[L_{+}(t)-L_{0}]=-\frac{\pi}{\sqrt{3}}.\label{bulk}
\end{equation}
The integral converges at the plateau precisely because $\alpha>1$.
The bulk term in $c(r)$ is thus $-\sqrt{3}\,r^{2}/(2\pi)$. Comparing
with Eq.~\eqref{expansion} gives $\epsilon_{\mathrm{bulk}}=-m^{2}/(4\sqrt{3})$
for Lee--Yang. By Eq.~\eqref{twice} the Potts bulk energy density
is twice this value.

\section{The first perturbative correction}

Romuald and I evaluated the integral $H(\alpha)$ in Eq.~\eqref{overlap}
numerically~\cite{BJ}. Let us now calculate it analytically by deforming
the integration contour. All we shall need is the amplitude $A$ of
the kink tail. A second derivation, using the Mellin transform, is
given in~\ref{app:mellin}.

An integration by parts gives
\[
H(\alpha)=\int ds\,e^{-\alpha s}U'(s)=\alpha\int ds\,e^{-\alpha s}U(s).
\]
The boundary term vanishes since $U(s)=O(e^{2\alpha s})$ on the left
and $U(s)\sim n_{0}e^{s}$ on the right.

\begin{figure}[t]
\begin{centering}
\includegraphics[width=0.9\columnwidth]{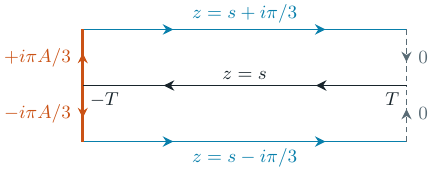}
\par\end{centering}
\caption{The labels give the contributions of the vertical sides as $T\to\infty$,
before multiplication by $e^{i\alpha b}$.}\label{fig:contour}
\end{figure}

\emph{Contour deformation.} Let us use Eq.~\eqref{defs} to eliminate
$U(s)$. The three integrals diverge separately on the plateau, so
we first restrict $s$ to $[-T,T]$. In the two shifted terms we put
$z=s+ib$, with $b=\pm\pi/3$. Since $e^{-\alpha s}=e^{i\alpha b}e^{-\alpha z}$,
we obtain
\begin{align*}
\int^{T}_{-T}ds\,e^{-\alpha s}U(s) & =\sum_{b=\pm\pi/3}e^{i\alpha b}\int^{T+ib}_{-T+ib}dz\,e^{-\alpha z}[\epsilon_{+}(z)-\epsilon_{0}]\\
 & \quad-(1-n_{0})\int^{T}_{-T}ds\,e^{-\alpha s}[\epsilon_{+}(s)-\epsilon_{0}].
\end{align*}
The same integrand appears on all three contours. By Eq.~\eqref{kink}
the ground-state kink is analytic in $|\operatorname{Im}z|<\pi/3$.
Approaching the edges of the strip from within, we can deform both
shifted contours back to the real axis as in Fig.~\ref{fig:contour}.

By Eq.~\eqref{exponent} the two phases add up to $1-n_{0}$, so
the real-axis integrals cancel for any $T$. Only the ends of the
contours remain. On the right the integrand decays as $e^{(1-\alpha)z}$.
On the left the kink tail $\epsilon_{+}(z)-\epsilon_{0}\sim Ae^{\alpha z}$
cancels the weight, leaving $A$ along the entire vertical segment.
Traversing it from $-T$ to $-T+ib$ gives $ibA$ as $T\to\infty$.
Thus, by Cauchy’s theorem, the shifted integral minus the real one
tends to $-ibA$. Restoring the phases, we find
\begin{equation}
H(\alpha)=-i\alpha A\sum_{b=\pm\pi/3}b\,e^{i\alpha b}=\frac{2\pi\alpha}{3}\sin\frac{\pi\alpha}{3}\,A.\label{moment}
\end{equation}

One factor of $A$ in Eq.~\eqref{three} came from the incoming antikink.
The other comes from the kink itself, by Eq.~\eqref{moment}. Thus
the first perturbative correction to $c(r)$ is
\begin{equation}
\boxed{{\displaystyle \delta c(r)=\frac{4\alpha}{\pi}\sin\frac{\pi\alpha}{3}\,A^{2}\left(\frac{r}{2}\right)^{2\alpha}.}}\label{main}
\end{equation}

\section{The identity state}

To determine the Lee--Yang mass gap we still need $b^{I}_{2}$ in
Eq.~\eqref{expansion}. Let us therefore turn to the first excited
state, which becomes the conformal vacuum $|I\rangle$ at small volume.
Since the one-point function of $\Phi$ vanishes in this state, we
expect the first perturbative correction to $c_{I}(r)$ at order $r^{24/5}$.

The kink $Y_{+}(s)$ now has just one zero in the strip $|\mathrm{Im}\,s|<\pi/3$.
It is a simple zero at $s=a$, and $Y_{+}$ is negative to its left~\cite{BJ,BLZ,DT}.
Omar el Deeb, Paul Pearce and I derived the excited-state TBA by following
the zeros of the lattice transfer matrix in the scaling limit~\cite{BEDP},
in agreement with Refs.~\cite{BLZ,DT}. On the real axis we take
$\epsilon_{+}=\log|Y_{+}|$ and $L_{+}=\log|1+Y^{-1}_{+}|$, keeping
the sign of $Y_{+}$ in $n=1/(1+Y_{+})$. The plateau is the other
root of $Y^{2}_{0}=1+Y_{0}$, namely $Y_{0}=(1-\sqrt{5})/2$. Thus
$\epsilon_{0}=L_{0}=\log|Y_{0}|$ and $n_{0}=1/Y^{2}_{0}>1$. The
remainder $U=L_{+}-L_{0}+n_{0}(\epsilon_{+}-\epsilon_{0})$ is still
quadratic to leading order on the plateau, but it no longer has the
interpretation of a relative entropy.

Since $1/Y_{0}=2\cos(4\pi/5)$, Eq.~\eqref{exponent} gives $\epsilon_{+}(s)-\epsilon_{0}\sim A_{I}e^{\alpha s}$
with $\alpha=12/5$. The overlap of the two tails therefore gives
just the power $r^{24/5}$ we were looking for.

Evaluating the $Y$-system~\eqref{ysys} at $s_{\pm}=a\pm i\pi/3$,
we find $Y_{+}(s_{\pm})=-1$ since $Y_{+}(a)=0$. With the principal-value
prescription at the real zero, the singularities of $L_{+}$ at these
points carry weights $\eta_{\pm}=\pm1/2$~\cite{BLZ,DT}. The kink
equation becomes
\begin{align}
\epsilon_{+}(s) & =e^{s}+q(s-a)-(\varphi\star L_{+})(s),\nonumber \\
q(u) & =\frac{1}{2}\log\frac{(\cosh u-1)(2\cosh u-1)}{(\cosh u+1)(2\cosh u+1)}.\label{source}
\end{align}
This is just $q(u)=\tfrac{1}{2}\log|S(u-i\pi/3)/S(u+i\pi/3)|$. The
roots also contribute to $\pi^{2}c_{I}(r)/6$. Adding both edges and
neglecting the root shifts for now gives
\[
-\pi\sqrt{3}\,r\cosh(B+a)=-\pi\sqrt{3}\left[e^{a}+\left(\frac{r}{2}\right)^{2}e^{-a}\right].
\]

\emph{The conformal and bulk terms.} Let us repeat the calculation
of Eq.~\eqref{dilog} with the new driving term $e^{s}+q(s-a)$.
To the left of the zero the integrand $\tfrac{1}{2}(\epsilon_{+}'L_{+}-\epsilon_{+}L_{+}')$
is now $-d\mathcal{L}(-Y_{+})/ds$. To the right it is still $-d\mathcal{L}(n)/ds$.
As we cross the zero, $-Y_{+}$ reaches zero and $n$ starts at one.
Thus
\begin{equation}
\mathrm{PV}\!\int ds\,[e^{s}+q'(s-a)]L_{+}(s)=\mathcal{L}(-Y_{0})+\mathcal{L}(1)=\frac{4\pi^{2}}{15}.\label{dilogI}
\end{equation}
We take the principal value at $s=a$. To isolate the integral involving
$q'$, let us continue Eq.~\eqref{source} from $s>a$ to $s_{+}$,
approaching it from inside the strip. The lowest quantization condition
gives $\mathrm{Im}\log Y_{+}(s_{+})=\pi$~\cite{BLZ}, while $\mathrm{Im}\,q(i\pi/3-i0)=\pi/2$.
Using $\mathrm{Im}\,\varphi(-u+i\pi/3-i0)=-\mathrm{PV}\,q'(u)$ we
find
\begin{equation}
\mathrm{PV}\!\int ds\,q'(s-a)L_{+}(s)=\pi^{2}-\pi\sqrt{3}\,e^{a}.\label{quantization}
\end{equation}
Subtracting Eq.~\eqref{quantization} from Eq.~\eqref{dilogI} leaves
a term $\pi\sqrt{3}\,e^{a}$ which cancels the discrete contribution.
We are left with $c_{I}(0)=-22/5$, the central charge of the Lee--Yang
model.

For the bulk term we only need $q(u)\sim-3e^{u}$ as $u\to-\infty$.
Cancelling the terms of order $e^{s}$ in Eq.~\eqref{source} as
we did for Eq.~\eqref{bulk} gives
\begin{equation}
\int ds\,e^{-s}[L_{+}(s)-L_{0}]=\pi\sqrt{3}\,e^{-a}-\frac{\pi}{\sqrt{3}}.\label{identitybulk}
\end{equation}
The term proportional to $e^{-a}$ again cancels against the roots.
We recover the same bulk energy density $\epsilon_{\mathrm{bulk}}=-m^{2}/(4\sqrt{3})$.

\emph{The first perturbative correction.} The incoming antikink tail
also shifts the roots. Using the linearized quantization conditions,
Romuald and I found that the shifts cancel between the integral and
the discrete contribution to $c_{I}(r)$ (see Eq.~(3.32) of Ref.~\cite{BJ}).
The remaining root term involves the tail evaluated at $s_{\pm}$.
Thus $H(\alpha)$ in Eq.~\eqref{three} is replaced by $H(\alpha)-D(\alpha)$,
where
\begin{equation}
D(p)=2\pi i\sum_{j=\pm}\eta_{j}e^{-ps_{j}}=2\pi e^{-pa}\sin\frac{\pi p}{3}.\label{discrete}
\end{equation}
Here $H(p)$ is a principal value at $s=a$, since $U'(s)=(n_{0}-1)/(s-a)+O(1)$
there.

\emph{Contour deformation.} Let us see how the same term arises from
the zero of $Y_{+}$. This time it is easier to start from $H(\alpha)$
in Eq.~\eqref{overlap} before integrating by parts. The logarithmic
derivative $\epsilon_{+}'(z)=Y_{+}'(z)/Y_{+}(z)$ is single valued
even when we go around the zero. Taking the logarithmic derivative
of the $Y$-system gives
\[
U'(s)=\sum_{b=\pm\pi/3}\epsilon_{+}'(s+ib)-(1-n_{0})\epsilon_{+}'(s).
\]
We again restrict $s$ to $[-T,T]$ and use the contours of Fig.~\ref{fig:contour},
now with the integrand $e^{-\alpha z}Y_{+}'(z)/Y_{+}(z)$. It is regular
at $s_{\pm}$, where $Y_{+}=-1$. Its only pole in the strip is at
$a$, with residue $e^{-\alpha a}$.

\begin{figure}[htbp]
\begin{centering}
\includegraphics[width=1\columnwidth]{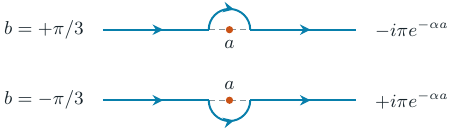}
\par\end{centering}
\caption{Both deformed paths run from left to right. The contributions of the
semicircles are shown before multiplication by $e^{i\alpha b}$.}\label{fig:identity}
\end{figure}

As we bring the two contours back to the real axis, one passes above
the pole and the other below it (Fig.~\ref{fig:identity}). The principal
values cancel by Eq.~\eqref{exponent} for each $T$. The upper semicircle
runs clockwise and the lower one anticlockwise. Restoring the phases,
their sum is
\[
i\pi e^{-\alpha a}\left(e^{-i\pi\alpha/3}-e^{i\pi\alpha/3}\right)=D(\alpha).
\]
This cancels the discrete term in $H(\alpha)-D(\alpha)$. On the right
the integrand vanishes and on the left it tends to $\alpha A_{I}$.
The left ends of the contours therefore give
\begin{equation}
H(\alpha)-D(\alpha)=\frac{2\pi\alpha}{3}\sin\frac{\pi\alpha}{3}\,A_{I}.\label{identityoverlap}
\end{equation}
The position of the zero has dropped out. Equation~\eqref{main}
applies also to the identity state, now with $\alpha=12/5$ and $A=A_{I}$.

\section{The mass gap and the three-point coupling}

All we still need for each state is the amplitude of its kink tail.
Let us write $A_{\Phi}$ for the ground-state amplitude $A$ to distinguish
it from $A_{I}$.

Both amplitudes were known. Bazhanov, Lukyanov and Zamolodchikov evaluated
the first two nonlocal integrals of motion in Eqs.~(A.2) and (A.7)
of Ref.~\cite{BLZ}. The first fixes $A_{\Phi}$. Since it vanishes
in the identity state, $A_{I}$ is fixed by the second~\cite{BJ}.
With the driving term normalized to $e^{s}$ we have
\begin{align}
A_{\Phi} & =\sqrt{5}\,\frac{\Gamma(1/5)\Gamma(2/5)}{\Gamma(4/5)}\,M^{-6/5},\nonumber \\
A_{I} & =-\frac{25(5+\sqrt{5})}{2}\,\frac{\Gamma(2/5)^{2}}{\Gamma(1/5)}\,M^{-12/5}.\label{amplitudes}
\end{align}
Here $M=2\sqrt{\pi}\,\Gamma(1/6)/\Gamma(2/3)$ fixes the scale of
the spectral parameter. The same amplitudes can be obtained from the
spectral determinant of a radial Schrödinger equation via the conformal
ODE/IM correspondence~\cite{DTQ,BLZQ,Watkins}. In~\ref{app:tails}
I show how to do this without using the mass gap or the three-point
coupling.

Equation~\eqref{main} now gives the coefficients of $r^{12/5}$
in the ground state and $r^{24/5}$ in the identity state,
\begin{equation}
b^{\Phi}_{1}=\frac{24\sin(2\pi/5)}{5\pi}\frac{A^{2}_{\Phi}}{2^{12/5}},\qquad b^{I}_{2}=\frac{48\sin(\pi/5)}{5\pi}\frac{A^{2}_{I}}{2^{24/5}}.\label{coeffs}
\end{equation}
The first expression agrees with Eq.~(5.7) of Tateo~\cite{Tateo},
obtained from the massive ODE/IM correspondence. The second is of
the same order in $r$ as the next correction to the ground state.
For the identity state we obtained it from the leading tail alone.

\emph{The three-state Potts model.} As we observed in Appendix~E
of Ref.~\cite{BJ}, the ground state suffices. By Eq.~\eqref{twice}
the second-order coefficient in the Potts vacuum is $2b^{\Phi}_{1}$.
Since $\rho=1$ and $h=2/5$, Eq.~\eqref{ctwo} gives $a^{I}_{2}=-c_{2}(2/5)$.
Putting these two coefficients into Eq.~\eqref{map} gives
\[
\kappa_{\mathrm{Potts}}=(2\pi)^{6/5}\sqrt{\frac{b^{\Phi}_{1}}{6c_{2}(2/5)}}.
\]
Inserting Eqs.~\eqref{amplitudes} and~\eqref{coeffs} and using
$\Gamma(x)\Gamma(1-x)=\pi/\sin(\pi x)$, we recover the mass gap in
the disordered phase~\cite{LT,Fateev},
\begin{equation}
m=\frac{M}{\pi}\left[\frac{\pi\lambda}{2}\sqrt{\frac{\Gamma(2/5)\Gamma(4/5)}{\Gamma(1/5)\Gamma(3/5)}}\right]^{5/6}.\label{pottsgap}
\end{equation}

\emph{The Lee--Yang model.} Here the ground state gives us only the
product $\kappa C$. This is why we needed the identity state. Recalling
that $\rho=i$ and $C_{\Phi\Phi\Phi}=iC$, we obtain from Eqs.~\eqref{first},
\eqref{ctwo} and~\eqref{map}
\begin{equation}
b^{I}_{2}=-12c_{2}(-1/5)\frac{\kappa^{2}}{(2\pi)^{24/5}},\qquad b^{\Phi}_{1}=\frac{24\pi\kappa C}{(2\pi)^{12/5}}.\label{match}
\end{equation}
The first equation gives $\kappa=(2\pi)^{12/5}\sqrt{-b^{I}_{2}/[12c_{2}(-1/5)]}$.
The square root is real since $c_{2}(-1/5)<0$. Using $\lambda=\kappa m^{12/5}$
we recover Alyosha’s mass--coupling relation~\cite{Zmass},
\begin{equation}
m=\frac{M}{\pi}\left[\frac{\Gamma(3/5)\Gamma(4/5)}{2\cdot5^{3/4}}\,\lambda\right]^{5/12}.\label{lygap}
\end{equation}

\emph{The three-point coupling.} Let us now return to the ground state.
Eliminating $\kappa$ from Eq.~\eqref{match} before inserting either
amplitude gives
\[
C=\frac{\sqrt{-3c_{2}(-1/5)}}{12\pi}\frac{b^{\Phi}_{1}}{\sqrt{b^{I}_{2}}}.
\]
The amplitudes enter only through $A^{2}_{\Phi}/|A_{I}|$. Since the
exponent of the identity tail is twice that of the ground-state tail,
the scale $M$ cancels. Inserting Eq.~\eqref{amplitudes} gives the
familiar Lee--Yang three-point coupling~\cite{Ztba,PT,DF},
\begin{equation}
C_{\Phi\Phi\Phi}=i\,\frac{\Gamma(1/5)\Gamma(6/5)}{\sqrt{2\cos(\pi/5)}\,\Gamma(3/5)\Gamma(4/5)}.\label{threepoint}
\end{equation}
Thus the quantity Alyosha used as input can itself be calculated from
the TBA once we know the relative normalization of the two tails.

\section{Conclusions}

Let us look back at the three integrals in Eq.~\eqref{three}. For
the conformal term Alyosha needed only the height of the plateau.
The bulk term follows from the asymptotics of the kernel once we know
that the kink approaches the plateau faster than $e^{s}$. For the
first perturbative correction we needed both the exponent and the
amplitude of the tail.

We expressed the overlap integral~\eqref{overlap} in terms of the
tail amplitude in two ways. In the contour calculation the amplitude
comes from the left ends of the contours. In~\ref{app:mellin} it
appears as the coefficient of a pole of the Mellin transform. A third
way to evaluate the ground-state integral would be to adapt Rutkevich’s
sine--Gordon calculation (Appendix~A of Ref.~\cite{Rut}). One
splits the rapidity integral at the centre of the plateau. After subtracting
the bulk term one can then calculate the correction from the two tails
near the centre.

The Mellin argument also applies in the repulsive regime of the sine--Gordon
model. Árpád Hegedűs obtained a similar integral for the expectation
value of the trace of the stress tensor~\cite{H}. Applying the method
of~\ref{app:mellin} to his Eq.~(5.6) for $j=k=1$, with both the
twist and the deformation set to zero, I recover his leading ultraviolet
coefficient. The relation between the trace and the ground-state energy
then gives precisely Rutkevich’s result, Eq.~(65) of Ref.~\cite{Rut}.

What I particularly like about Alyosha’s idea is that we can always
put the theory on a circle. Varying its circumference requires no
extra symmetry. We can thus derive mass--coupling relations even
in theories like the Lee--Yang model, where there is no suitable
conserved charge to couple to an external field. It would be nice
to extend this calculation to theories with several diagonally scattering
particles and eventually to TBA equations with magnons.

\newpage{}

\section*{Acknowledgements}

I am deeply grateful to Alyosha Zamolodchikov for the time we spent
together, for our many discussions and for the insights into integrable
models that he so generously shared with me.

I would also like to thank ChatGPT for many useful discussions, for
carrying out calculations and for helping me write this letter.

This work was supported by the Hungarian Ministry of Culture and Innovation
and the National Research, Development and Innovation Office (NKFIH)
through NKKP Advanced grant No.~152467.

\appendix

\section{The Mellin transform of the kink equation}\label{app:mellin}

At the left end of the contour in Fig.~\ref{fig:contour} the weight
$e^{-\alpha s}$ just cancelled the decay of the kink tail. Let us
use this observation to calculate $H(\alpha)$ on the real axis.

\emph{The ground state.} Integrating Eq.~\eqref{overlap} by parts
we obtain $H(\alpha)=\alpha\widehat{U}(\alpha)$, where $\widehat{U}(p)=\int ds\,e^{-ps}U(s)$
is the Mellin transform in the variable $e^{s}$. Recall that
\[
U=L_{+}-L_{0}+n_{0}(\epsilon_{+}-\epsilon_{0}).
\]
With the weight $e^{-\alpha s}$ the two terms tend to $-n_{0}A$
and $n_{0}A$ on the plateau. Only their sum is integrable. Let us
first take $1<p<\alpha$ so we can integrate them separately.

To relate the two integrals we need the kink equation. Its driving
term $e^{s}$ has no Mellin transform, but we can write it as a convolution
by multiplying the bulk integral~\eqref{bulk} by $-\sqrt{3}\,e^{s}/\pi$.
Subtracting the plateau equation from Eq.~\eqref{kink} then gives
\begin{align}
\epsilon_{+}-\epsilon_{0} & =-\overline{\varphi}\star(L_{+}-L_{0}),\nonumber \\
\overline{\varphi}(s) & =\varphi(s)+2\sqrt{3}\,e^{s}=\frac{2\sqrt{3}\,e^{5s}}{1+e^{2s}+e^{4s}}.\label{sub}
\end{align}
The new kernel has a Mellin transform for $1<p<5$. Putting $x=e^{-2s}$
we find
\begin{equation}
\frac{\widehat{\overline{\varphi}}(p)}{2\pi}=\frac{\sqrt{3}}{2\pi}\int^{\infty}_{0}\frac{x^{(p-3)/2}\,dx}{1+x+x^{2}}=\frac{1}{1-2\cos(\pi p/3)}.\label{kernelMellin}
\end{equation}
In the last step we wrote $1+x+x^{2}=(x+e^{i\pi/3})(x+e^{-i\pi/3})$
and used Euler’s beta integral on each partial fraction. This works
directly for $1<p<3$, which covers both states. Analytic continuation
extends the result to the full strip.

The Mellin transform turns the convolution in Eq.~\eqref{sub} into
a product. Eliminating the transform of $L_{+}-L_{0}$ we obtain
\begin{equation}
\widehat{U}(p)=\underbrace{[2\cos(\pi p/3)-1+n_{0}]}_{F(p)}\int ds\,e^{-ps}[\epsilon_{+}(s)-\epsilon_{0}].\label{mellin}
\end{equation}
By Eq.~\eqref{exponent} we have $F(\alpha)=0$. As $p$ approaches
$\alpha$ from below, the kink tail gives a pole,
\[
A\int^{0}_{-\infty}ds\,e^{(\alpha-p)s}=\frac{A}{\alpha-p}.
\]
Since $F(p)\sim F'(\alpha)(p-\alpha)$, only this pole contributes
in the limit. Multiplying by $\alpha$ we recover Eq.~\eqref{moment},
\begin{equation}
H(\alpha)=-\alpha F'(\alpha)A=\frac{2\pi\alpha}{3}\sin\frac{\pi\alpha}{3}\,A.\label{Mellinlimit}
\end{equation}

\emph{The identity state.} Let us see how the two semicircles around
the zero of $Y_{+}$ reappear here. Using the bulk integral~\eqref{identitybulk}
in Eq.~\eqref{source} we find
\[
\epsilon_{+}(s)-\epsilon_{0}=\overline{q}(s-a)-[\overline{\varphi}\star(L_{+}-L_{0})](s),
\]
where $\overline{q}(u)=q(u)+3e^{u}$. Like $\overline{\varphi}$,
$\overline{q}$ decays as $e^{5u}$ on the left and grows as $e^{u}$
on the right. To take its transform we integrate by parts, use $q'(u)=3\cosh(2u)/\sinh(3u)$
and put $x=e^{u}$. This gives
\begin{equation}
p\widehat{\overline{q}}(p)=3\,\mathrm{PV}\!\int^{\infty}_{0}\!\frac{x^{4-p}+x^{6-p}}{x^{6}-1}\,dx=\frac{2\pi\sin(\pi p/3)}{1-2\cos(\pi p/3)}.\label{sourceMellin}
\end{equation}
Here we used $\mathrm{PV}\int^{\infty}_{0}x^{v-1}dx/(x^{6}-1)=-(\pi/6)\cot(\pi v/6)$
for $0<v<6$.

Eliminating the transform of $L_{+}-L_{0}$ cancels the common denominator
in Eqs.~\eqref{kernelMellin} and~\eqref{sourceMellin}. With the
factor $e^{-pa}$ from the shift by $a$ we recognize $D(p)$ of Eq.~\eqref{discrete},
\begin{equation}
F(p)\int ds\,e^{-ps}[\epsilon_{+}(s)-\epsilon_{0}]=\widehat{U}(p)-\frac{D(p)}{p}.\label{excited}
\end{equation}
Near the zero $U(s)=(n_{0}-1)\log|s-a|+\mathrm{const.}+O(s-a)$. Integrating
by parts in $H(p)$ we omit $(a-\delta,a+\delta)$. The boundary terms
cancel as $\delta\to0$, so again $H(p)=p\widehat{U}(p)$. Letting
$p$ approach $\alpha=12/5$ we find
\[
H(\alpha)-D(\alpha)=-\alpha F'(\alpha)A_{I}.
\]
This is Eq.~\eqref{identityoverlap}. The source in the kink equation
has given us exactly the contribution of the two semicircles in Fig.~\ref{fig:identity}.

\emph{Several particle species.} Suppose $F(p)$ in Eq.~\eqref{mellin}
is now a matrix and $A$ a vector of tail amplitudes. If $\det F(p)$
has a simple zero at $\alpha$, we choose a nonzero $v$ such that
$v^{\mathrm{T}}F(\alpha)=0$. Multiplying by $v^{\mathrm{T}}$ we
again pick out the pole $A/(\alpha-p)$,
\[
v^{\mathrm{T}}\widehat{U}(\alpha)=-v^{\mathrm{T}}F'(\alpha)A.
\]
In each theory we must check which combination enters the energy and
include any contributions from the roots.

\section{The amplitudes of the kink tails}\label{app:tails}

The $Y$-system fixes the exponent of the tail but leaves its amplitude
free. Indeed, shifting $s$ by $s_{0}$ leaves the equation unchanged
and multiplies $A$ by $e^{\alpha s_{0}}$. To fix $A$ we have to
relate the two ends of the kink,
\[
\epsilon_{+}(s)\sim e^{s}\quad(s\to+\infty),\qquad\epsilon_{+}(s)-\epsilon_{0}\sim Ae^{\alpha s}\quad(s\to-\infty).
\]
The ODE/IM correspondence~\cite{DTode,DTQ,BLZQ} identifies $Y_{+}$
with an eigenvalue $T(z)$ of the conformal transfer matrix. The plateau
corresponds to small values of the spectral parameter $z$.

\emph{Fixing the scale.} Let us start from the radial Schrödinger
equation
\begin{equation}
\left[-\frac{d^{2}}{dx^{2}}+x^{3}+\frac{l(l+1)}{x^{2}}\right]\psi=5^{6/5}z\psi,\label{ode}
\end{equation}
with $l=0$ for $|\Phi\rangle$ and $l=1$ for $|I\rangle$. The spectral
determinant $Q(z)$ vanishes whenever the solution decaying at infinity
is also regular at the origin, $\psi\sim x^{l+1}$. We choose $Q(0)=1$.

In the notation of Ref.~\cite{BLZQ} we have $\beta^{2}=2/5$ and
momentum $p=\eta=(2l+1)/10$. The Stokes multiplier of Eq.~\eqref{ode}
is our $T(z)$. With $w=e^{2\pi i\eta}$ and $\omega=e^{4\pi i/5}$
it satisfies Baxter’s equation~\cite{DTQ,BLZTQ}
\begin{equation}
T(z)Q(z)=wQ(\omega z)+w^{-1}Q(\omega^{-1}z).\label{TQ}
\end{equation}
At $z=0$ we recognize our two plateaux. Indeed, $T(0)=2\cos(2\pi\eta)=Y_{0}$
is positive for $l=0$ and negative for $l=1$.

Let us now go to the other end of the kink. For large positive $z$
the WKB approximation gives $\log T(z)\sim Mz^{5/6}$, with
\begin{equation}
M=5\sqrt{3}\int^{\infty}_{0}\!\!dt\,(\sqrt{1+t^{3}}-t^{3/2})=\frac{2\sqrt{\pi}\,\Gamma(1/6)}{\Gamma(2/3)}.\label{WKB}
\end{equation}
The factor $\sqrt{3}=2\cos(\pi/6)$ comes from adding the WKB exponents
at the two rotated arguments in the Stokes Wronskian. Matching $Mz^{5/6}$
to the driving term $e^{s}$ fixes the scale,
\begin{equation}
Y_{+}(s)=T(z),\qquad z=M^{-6/5}e^{6s/5}.\label{scales}
\end{equation}
The tail follows by expanding $\log|T(z)/T(0)|$ at $z=0$.

\emph{Expanding the spectral determinant.} It is easier to expand
$Q$ first and then use Eq.~\eqref{TQ}. Writing $\psi=\sqrt{x}\,f(y,z)$
with $y=x^{5}/25$ we get from Eq.~\eqref{ode}
\[
[(y\partial_{y})^{2}-\eta^{2}]f=(y-zy^{2/5})f.
\]
At $z=0$ the decaying solution is $f(y,0)=2K_{2\eta}(2\sqrt{y})$,
where $K_{\nu}$ is the modified Bessel function. For general $z$
we normalize $f$ so that $f(y,z)/f(y,0)\to1$ as $y\to\infty$.

Let us use the same trick as in~\ref{app:mellin}. There a pole of
the Mellin transform gave us the amplitude of the tail. Here we want
the coefficient of the irregular solution $\psi\sim x^{-l}$ at the
origin, since it vanishes precisely at the eigenvalues. In $f$ this
term is proportional to $y^{-\eta}$, so we look for a pole at $u=\eta$.
Dividing the Mellin transform by its value at $z=0$ we get
\begin{equation}
P(u,z)=\frac{\int^{\infty}_{0}dy\,y^{u-1}f(y,z)}{\Gamma(u+\eta)\Gamma(u-\eta)},\qquad\mathrm{Re}\,u>\eta.\label{P}
\end{equation}
At $u=\eta$ the residue of the numerator is just the coefficient
of $y^{-\eta}$. This coefficient is proportional to the Wronskian
of the decaying and regular solutions. As an entire function of $z$
of order $5/6$, it is fixed by its zeros up to a constant~\cite{DTQ,BLZQ}.
Dividing by the corresponding residue at $z=0$ fixes the normalization,
so $Q(z)=P(\eta,z)$.

The two powers of $y$ in the differential equation simply shift the
argument of the Mellin transform. Integrating by parts and writing
$b=2/5$ we find
\begin{align}
P(u,z) & =P(u+1,z)-zh(u)P(u+b,z),\nonumber \\
h(u) & =\frac{\Gamma(u+b+\eta)\Gamma(u+b-\eta)}{\Gamma(u+1+\eta)\Gamma(u+1-\eta)}.\label{rec}
\end{align}
For large positive $u$ the integral is dominated by large $y$, where
$f(y,z)/f(y,0)$ tends to one. Thus $P(u,z)\to1$. Adding Eq.~\eqref{rec}
at $u,u+1,\ldots$ we obtain
\[
P(u,z)=1-z\sum_{m\geq0}h(u+m)P(u+b+m,z).
\]
The sum converges since $h(u)\sim u^{-6/5}$. Let us put $u=\eta$
and iterate. Each step increases the argument of $P$ by $b$ plus
a nonnegative integer. Let $m_{j}$ be the sum of the first $j$ such
integers. Then $Q(z)=1+\sum_{n\geq1}(-z)^{n}S_{n}$, where
\[
S_{n}=\sum_{0\leq m_{1}\leq\cdots\leq m_{n}}\prod^{n}_{j=1}h\bigl(\eta+(j-1)b+m_{j}\bigr).
\]
Fendley, Lesage and Saleur~\cite{FLSjack} found these sums using
Jack polynomials to expand the boundary sine--Gordon partition function.
To compare with Eq.~(4.2) of Ref.~\cite{FLS}, we set $g=b$, continue
$p$ to $2\eta$ and reverse the order of the indices. We find $S_{n}=\Gamma(b)^{2n}I_{2n}(2\eta)$.

For $l=0$ we can also read off $S_{n}$ from Eq.~(4.26) of Tateo~\cite{Tateo}.
Take the plus sign, keep only the constant perturbation and let the
upper limit go to infinity. Tateo expands two solutions at the origin
and compares their growth at infinity. Here we follow the decaying
solution in the opposite direction.

In terms of the zeros $z_{n}$ of $Q$ we have $S_{1}=\sum_{n}z^{-1}_{n}$
and $2S_{2}=S^{2}_{1}-\sum_{n}z^{-2}_{n}$. Watkins~\cite{Watkins}
gives the sums over the eigenvalues $5^{6/5}z_{n}$ in Eqs.~(2.5a,b)
and relates them to the nonlocal integrals of motion in Sec.~3.2.

\emph{The two amplitudes.} In the ground state $l=0$ and $w\omega=-1$,
so Eq.~\eqref{TQ} gives $T(z)/T(0)=1+\sqrt{5}\,S_{1}z+O(z^{2})$.
Using Gauss’s summation formula for $S_{1}$ and Eq.~\eqref{scales}
for $z$ we find
\begin{equation}
S_{1}=\frac{\Gamma(1/5)\Gamma(2/5)}{\Gamma(4/5)},\qquad A_{\Phi}=\sqrt{5}\,S_{1}M^{-6/5}.\label{amplPhi}
\end{equation}
For the identity state $l=1$, so $2\eta=1-b$ as in Eq.~(A.7) of
Ref.~\cite{BLZ}. Thus $w\omega+(w\omega)^{-1}=Y_{0}$. The linear
term cancels, leaving $T(z)=Y_{0}+\sqrt{5}\,S_{2}z^{2}+O(z^{3})$.
Since $z\propto e^{6s/5}$, the tail indeed starts at $e^{12s/5}$.
We now need
\[
S_{2}=\sum_{0\le m\le n}\frac{\Gamma(m+2/5)}{\Gamma(m+8/5)}\frac{\Gamma(n+4/5)}{\Gamma(n+2)}.
\]
The sum over $n$ telescopes to $5\Gamma(m+4/5)/\Gamma(m+1)$. Since
$Y_{0}<0$, the amplitude is negative. Using Gauss’s formula once
more we recover the second result in Eq.~\eqref{amplitudes},
\begin{equation}
S_{2}=\frac{25\Gamma(2/5)^{2}}{\Gamma(1/5)},\qquad A_{I}=\frac{\sqrt{5}}{Y_{0}}\,S_{2}M^{-12/5}.\label{amplI}
\end{equation}

\end{document}